\documentclass[aps,floatfix,nofootinbib,amsmath,amssymb,amsfonts,notitlepage,superscriptaddress, twocolumn, prl]{revtex4-2}

\usepackage[T1]{fontenc}
\usepackage[latin9]{inputenc}
\usepackage{lmodern} 
\usepackage{color}
\usepackage{bbold}
\usepackage{dsfont}
\usepackage{graphicx}
\usepackage{comment}
\usepackage[caption=false]{subfig}
\usepackage[colorlinks]{hyperref}
\usepackage[bottom]{footmisc}
\usepackage{enumerate}
\usepackage{float}
\usepackage{mathtools}
\usepackage{accents}

\usepackage{empheq}
\usepackage{tikz}
\usepackage[normalem]{ulem}
\DeclareMathAlphabet\mbc{OMS}{cmsy}{b}{n}
\usepackage{balance}

\begin{document}

\newcommand{\ks}[1]{{\textcolor{teal}{[KS: #1]}}}
\newcommand{\cj}[1]{{\textcolor{blue}{CJ: #1}}}
\newcommand{\ab}[1]{{\textcolor{green}{[AB: #1]}}}

\global\long\def\eqn#1{\begin{align}#1\end{align}}
\global\long\def\com#1{}
\global\long\def\vec#1{\overrightarrow{#1}}
\global\long\def\ket#1{\left|#1\right\rangle }
\global\long\def\bra#1{\left\langle #1\right|}
\global\long\def\bkt#1{\left(#1\right)}
\global\long\def\sbkt#1{\left[#1\right]}
\global\long\def\cbkt#1{\left\{#1\right\}}
\global\long\def\vbkt#1{\left|#1\right|}
\global\long\def\abs#1{\left\vert#1\right\vert}
\global\long\def\cev#1{\overleftarrow{#1}}
\global\long\def\der#1#2{\frac{{\mathrm{d}}#1}{{\mathrm{d}}#2}}
\global\long\def\pard#1#2{\frac{{\partial}#1}{{\partial}#2}}
\global\long\def\re{\mathrm{Re}}
\global\long\def\im{\mathrm{Im}}
\global\long\def\norm#1{\left\Vert#1\right\Vert}
\global\long\def\dd{\mathrm{d}}
\global\long\def\ddd{\mathcal{D}}
\global\long\def\hmb#1{\hat{\mathbf #1}}
\global\long\def\avg#1{\left\langle #1 \right\rangle}
\global\long\def\mr#1{\mathrm{#1}}
\global\long\def\mb#1{{\mathbf #1}}
\global\long\def\mc#1{\mathcal{#1}}
\global\long\def\tr{\mathrm{Tr}}
\global\long\def\dbar#1{\Bar{\Bar{#1}}}

\global\long\def\ubar#1{\underaccent{\bar}{#1}}
\global\long\def\ii{\mathrm{i}}

\global\long\def\nth{$n^{\mathrm{th}}$\,}
\global\long\def\mth{$m^{\mathrm{th}}$\,}
\global\long\def\non{\nonumber}

\global\long\def\ubar#1{\underaccent{\bar}{#1}}

\newcommand{\orange}[1]{{\color{orange} {#1}}}
\newcommand{\cyan}[1]{{\color{cyan} {#1}}}
\newcommand{\blue}[1]{{\color{blue} {#1}}}
\newcommand{\yellow}[1]{{\color{yellow} {#1}}}
\newcommand{\green}[1]{{\color{green} {#1}}}
\newcommand{\red}[1]{{\color{red} {#1}}}
\global\long\def\todo#1{\orange{{$\bigstar$ \cyan{\bf\sc #1}}$\bigstar$} }

\title{Quantum Fisher information description of decoherence and fluctuation forces}

\author{Clemens Jakubec }
\email{clemens.jakubec@tuwien.ac.at}
\affiliation{Vienna Center for Quantum Science and Technology, Atominstitut, TU Wien, Stadionallee 2, 1020 Vienna, Austria}

\author{Kanu Sinha}
\email{kanu@arizona.edu}
\affiliation{Wyant College of Optical Sciences and Department of Physics, University of Arizona, Tucson, Arizona 85721, USA}

\begin{abstract}

We establish a relation between the decoherence of an open quantum system and the quantum Fisher information (QFI) encoded in its environment pertaining to a  specific system observable. Considering a factorized system-environment interaction, we derive a general bound on the transfer of system  coherence in terms of the environment QFI associated with the system observables.
As an extension of this result, we describe the  spatial decoherence and fluctuation forces on a neutral object immersed in a thermal electromagnetic field in terms of the QFI matrix encoded in the field pertaining to the object's position, and the corresponding Wigner-Smith operator.
\end{abstract}

\maketitle

\textit{Introduction.}---The interaction between an open quantum system and its environment gives rise to decoherence, dissipation and energy renormalization in the reduced system dynamics, while imprinting information about the system state onto the environment. A well-known example of this phenomenon is the description of system decoherence in terms of which-path information gained by the environment~\cite{Zurek1981, Joos1985, Zurek2003, schlosshauer2007decoherence}. As the system and environment become correlated over the course of their joint evolution, the environment acts as an autonomous measurement apparatus that acquires information about the system's quantum state~\cite{Zurek1979, Schwinger1988, Scully1989, Stern1990, Mandel1991}. The sensitivity with which the environment can resolve a system observable thus limits its coherence~\cite{BraginskyThorne, Englert1996}. 

Previous works have characterized decoherence and information flow for a system in terms of the quantum Fisher information (QFI) encoded in the system density matrix~\cite{Lu2010, Zhong2013, Nolan2017}. Additionally, recent works on quantum Darwinism  have developed explicit connections between decoherence and the environment's QFI for the quantum Brownian motion model~\cite{Lee2024} and for pure-dephasing spin environments~\cite{Kiely2026}. These works motivate the question: \textit{Does the QFI acquired by the environment impose a general bound on system coherence beyond  specific models?}

Furthermore, the QFI carried by an environment can also characterize the mechanical backaction exerted on a system. Recent works in optical metrology have established a connection between the scattering matrix for a classical optical medium  and the QFI carried by an  illuminating field~\cite{ Bouchet2021}. This relation establishes a wave-like character of Fisher information, determining its flow in terms of a continuity equation~\cite{Hupfl2024}, which can be used to manipulate forces and torques on the scattering objects~\cite{Rachbauer_24, Horodynski2020}. Thus a classical illuminating field can simultaneously act as a means of controlling both the information flow from and the mechanical backaction on a scatterer, motivating the question: \textit{How can the QFI encoded in a quantized field characterize the decoherence and forces induced by its fluctuations?}

In this Letter, we relate the nonequilibrium coherence dynamics of an open quantum system and the equilibrium fluctuation-induced forces on a neutral object to the QFI encoded in their respective environments. Assuming an initially uncorrelated system and environment coupled via a factorized Hamiltonian of the form $ \hat H_{SE} = \hbar g \hat A_S \otimes \hat B_E $, we establish a relation between the evolution of system coherence $\rho_S (a_m, a_n;0)\rightarrow\rho_S (a_m, a_n;t)$ and the overlap between the environment states conditioned on the system eigenstates. Further considering  the system observable to have a continuous spectrum, we identify the system eigenvalues as parameters, relating the  fidelity between the environment states to the QFI associated with system variables. This yields a bound on the system's decoherence in terms of the QFI encoded in the environment. We show that this bound is saturated for pure dephasing interactions and for pure initial environment states. As an application and extension of this result, we derive the fluctuation-induced force and spatial decoherence of a neutral object immersed in a field at thermal equilibrium in terms of the QFI in the field pertaining to the  object's position, and the corresponding Wigner-Smith operator~\cite{Smith1960}.

\textit{Bound on system coherence transfer  in terms of fidelity of environment states.---} 
\label{sec:general_bound}
Let us consider a system $ \mc S$ interacting with an environment $\mc{E}$, with the total Hamiltonian $ \hat H = \hat H_S + \hat H_E + \hat H_{SE}$, where the interaction Hamiltonian $\hat H_{SE} = \hbar g\hat A_S \otimes \hat B_E$ depends on the system observable $ \hat A_S  = \int \dd a_m a_m\ket{a_m}\bra{a_m}$, which is diagonal in the $ \cbkt{\ket{a_m}}$ basis, with $g$ as the system-environment coupling strength. The interaction Hamiltonian $\hat H_{SE}$ need not commute with the free system and environment Hamiltonians $\hat H_S $ and $ \hat H_E$. We assume an initially uncorrelated state $\hat\rho_S(0)\otimes\hat\rho_E(0)$, with the initial environment state diagonalized as $\hat\rho_E(0)=\sum_\mu p_\mu\ket{\phi_\mu}\bra{\phi_\mu}$.

The time-evolved density operator of the system can be generally expressed as:
\eqn{
\label{eq:rho_Xmn}
\hat\rho_S(t)= &\int \dd a_m \int \dd a_n\rho_S(a_m,a_n;0)\hat G[a_m, a_n;t],
}
with 
\eqn{
\label{eq:Gmn}
&\hat G[a_m, a_n;t]\non\\
&\equiv \tr_E\sbkt{ \hat{\mc U}_{SE}(t,0) \ket{a_m}\bra{a_n}\otimes\hat\rho_E(0) \hat{\mc U}_{SE}^\dagger(t,0) },
}
defined as the \textit{coherence propagator} which describes how the initial  coherence $ \rho_S (a_m,a_n;0)$ contributes to different elements of the final system density operator.  Here $ \hat{\mc U}_{SE}(t,0)=\mc T\exp\sbkt{-\frac{\ii}{\hbar}\int_0^t\dd\tau\,\tilde H_{SE}(\tau)}$ is the joint system-environment evolution operator in the interaction picture. 

We  define the \textit{coherence transfer} associated with the coherence element $ \rho_S (a_m,a_n;t)$ as:
\eqn{
\label{eq:Dmn_general}
D(a_m,a_n;t)
\equiv
\bra{a_m}\hat G[a_m,a_n;t]\ket{a_n}.
} Note that in general   $ \rho_S (a_m,a_n;t)$ can have additional contributions from other initial density matrix elements through $ \hat G [a_p,a_q;t] $. 
The norm of the coherence transfer can be thus bounded by the trace norm of the coherence propagator~\cite{Watrous2018}:
\eqn{
\label{eq:Dmn_norm}
\abs{D(a_m,a_n;t)} \leq \norm{\hat G[a_m,a_n;t]}_1,
}
where $\left\Vert\hat X\right\Vert_1\equiv\tr\sbkt{\sqrt{\hat X^\dagger\hat X}}$. This bound accounts for redistribution of the initial coherence among different system matrix elements, which must exceed the coherence transfer.

\begin{figure}[t]
    \centering
    \includegraphics[width=\linewidth]{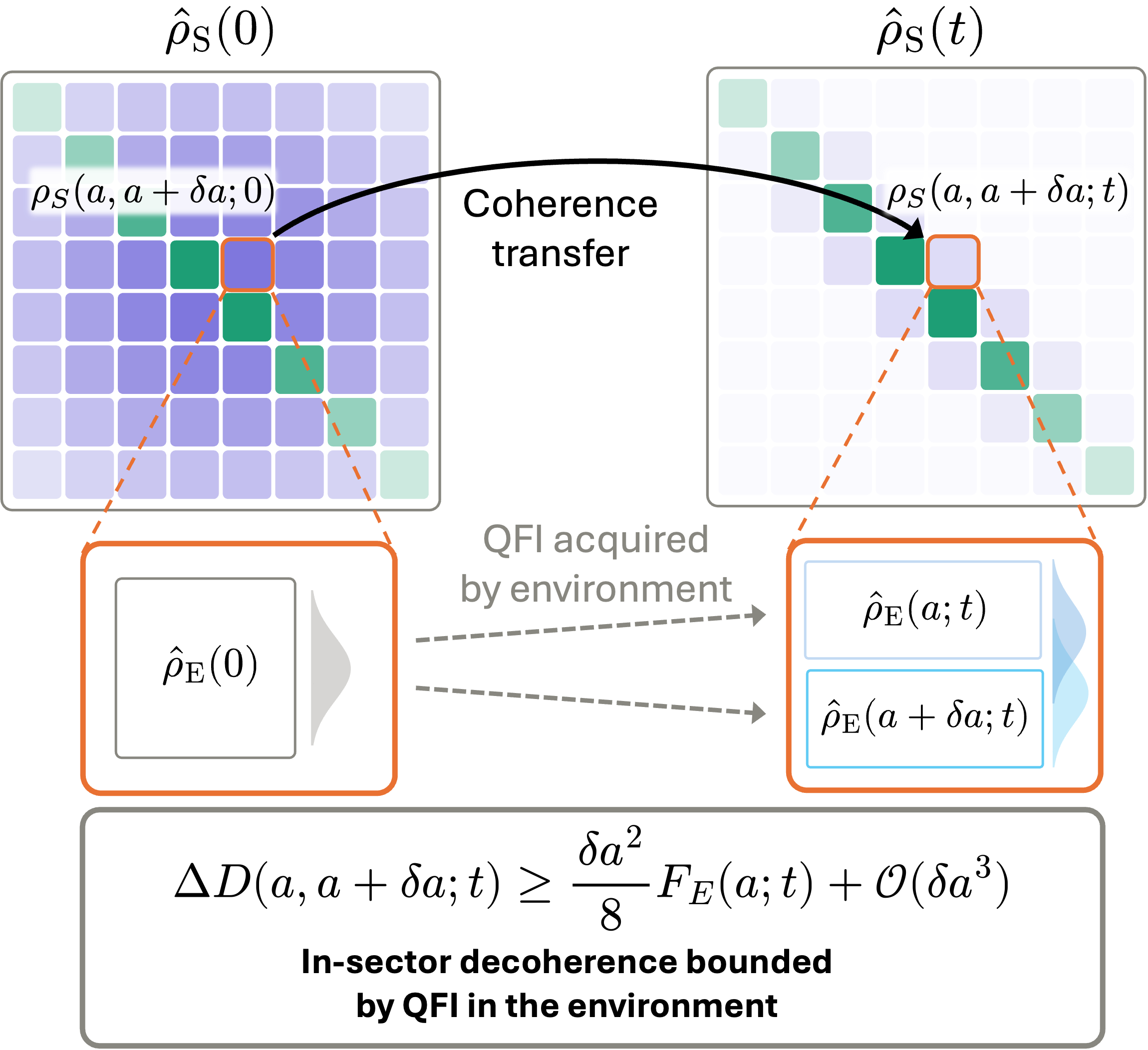}
    \caption{Schematic of the bound on  decoherence in Eq. \eqref{eq:decoherence QFI bound}  The  coherence transfer $\abs{D(a,a+\delta a;t)}$ that describes the evolution of a particular coherence $\hat \rho_S (a,a+\delta a;t)$ is lower-bounded by the QFI aquired by the environment, determined by the 
    root fidelity $f\bkt{\hat\rho_E(a;t),\hat\rho_E(a+\delta a;t)}$ between the environmental state $\hat\rho_\mr E$ at time $t$ conditioned on the system being in the eigenstate $\ket{a}$ and $\ket{a+\delta a}$.\label{fig:fig1}  }
\end{figure}

We now relate the  trace norm of the coherence propagator $\norm{\hat G [a_m,a_n;t]}_1$ to the distinguishability of the environmental states generated by the two initial system states $ \ket{a_m}$ and $ \ket{a_n}$. For a mixed initial state of the \textit{physical environment} $\mc{E}$, we introduce an \textit{auxiliary environment} $\mc{A}$ that purifies the total initial environment state as~\cite{NielsenChuang2010}:
\eqn{
\label{eq:environment_purification}
\ket{\Phi}_{EA}=\sum_\mu\sqrt{p_\mu}\ket{\phi_\mu}_E\ket{\mu}_A,
}
where the states $ \cbkt{\ket{\mu}_A}$ form an orthonormal basis in the Hilbert space of  the auxiliary environment.
The joint pure state of the time-evolved system, and the physical and auxiliary environments, starting with the initial pure state $ \ket{a_{j}}_S\ket{\Phi}_{EA}$ ($ j = m,n$), is thus:
\eqn{
\label{eq:Psi_mn}
\ket{\Psi(t; a_j)}_{SEA}
\equiv
\bkt{\hat{\mc U}_{SE}(t,0)\otimes\mathbb 1_A}
\ket{a_j}_S\ket{\Phi}_{EA},
}
where we have assumed that the auxiliary environment does not evolve in time.

The above purified state of the system and the environment allows us to express both the coherence propagator for the system, as well as the reduced state of the total (physical + auxiliary) environment, conditioned on the system state $ \ket{a_{j}}$, as follows:
\eqn{
\label{eq:Gmnpure}
\hat G[a_m, a_n; t]
=&
\tr_{EA}\sbkt{\ket{\Psi(t; a_m)}\bra{\Psi(t; a_n)}},\\
\label{eq:sigma_ER}
\hat\sigma_{EA}(t; a_j)
\equiv&
\tr_S\sbkt{\ket{\Psi(t; a_j)}\bra{\Psi(t; a_j)}},
}
where $ \hat \sigma_{EA}(t;a_j)$ represents the state of the total environment conditioned on the initial system state.

One can thus relate the trace norm of the system's coherence propagator $\norm{\hat G[a_m, a_n; t]}_1$ to the fidelity between the  total (physical + auxiliary) environment states, $ \hat \sigma_{EA}(a_m,t)$ and $ \hat \sigma_{EA}(a_n,t)$,  resulting from the two distinct system states $ {\ket{a_m}}$ and $ \ket{a_n}$:
\eqn{
\label{eq:trace_norm_fidelity}
\norm{\hat G[a_m, a_n; t]}_1
=
f\bkt{\hat\sigma_{EA}(a_m;t),\hat\sigma_{EA}(a_n;t)},
}
where  the root fidelity, defined as $f(\hat\rho_1,\hat\rho_2) \equiv \tr\sqrt{\sqrt{\hat\rho_1}\hat\rho_2\sqrt{\hat\rho_1}}$,  quantifies the distinguishability of the conditional environment states.  A similar relation was established in the context of consistent histories framework between the decoherence functional and fidelity between corresponding conditional environment states~\cite{Riedel2016} and also in the context of noisy quantum-enhanced metrology \cite{Escher2011}.

We now observe that the root fidelity increases under the partial trace such that~\cite{NielsenChuang2010}\eqn{\label{eq:fsigma}f\bkt{\hat\sigma_{EA}(a_m;t),\hat\sigma_{EA}(a_n;t)}
\leq
f\bkt{\hat\rho_E(a_m;t),\hat\rho_E(a_n;t)},} where the conditional environmental states associated with the two initial system states are
\eqn{\label{eq:envcond}\hat\rho_E(a_j;t)& = \tr_A\sbkt{\hat \sigma_{EA}(a_j;t)}\non\\
&=\tr_S\sbkt{ \hat{\mc U}_{SE}(t,0) \bkt{\ket {a_j}\bra {a_j}\otimes\hat\rho_E(0)} \hat{\mc U}_{SE}^\dagger(t,0)}.
}

Eqs.~\eqref{eq:Dmn_norm}, \eqref{eq:trace_norm_fidelity} and \eqref{eq:fsigma} thus yield:
\begin{widetext}
\eqn{
\label{eq:decohernce fidelity}
\abs{D(a_m, a_n;t)}
\leq
\left\Vert\hat G[a_m, a_n; t]\right\Vert_1
=
f\bkt{\hat\sigma_{EA}(a_m;t),\hat\sigma_{EA}(a_n;t)}
\leq
f\bkt{\hat\rho_E(a_m;t),\hat\rho_E(a_n;t)}.
}
\end{widetext}
This establishes a connection between the system coherence dynamics and the fidelity of environment states conditioned on system eigenstates. We note that while the first two parts in the above relation pertain to the reduced system dynamics, the last two parts correspond to the information in the quantum states of the environment. As we will discuss below, the first inequality is saturated for pure dephasing, while the second will be saturated for pure environment states.  We further remark that while we have considered the system Hilbert space to be continuous here, the above bound holds for both discrete and continuous variable quantum systems.

\textit{Decoherence bounded by environment QFI.}---We now treat the eigenvalues of the system observable $ \hat A_S$ as \textit{parameters} encoded in the environment, analogous to classical parameter estimation via a measurement apparatus. Following this treatment, we now use Eq.~\eqref{eq:decohernce fidelity} to connect the system decoherence in the $\cbkt{ \ket{a}}$ basis with the QFI present in the environment pertaining to the eigenvalues $a$. 

 For two nearby values of the system observable  $a$ and $a+\delta a$, the root fidelity can be expressed in terms of the QFI $ F_E (a; t)$ encoded in the physical environment~\cite{Braunstein_Caves1994} 
\eqn{\label{eq:fidqfi}f\bkt{\hat\rho_E(a;t),\hat\rho_E(a+\delta a;t)}=1-\frac{1}{8} F_E(a;t)\delta a^2+\mc O\bkt{\delta a^3},}
where $ F_E (a,t)$ is the QFI associated with the environment's state for estimating the system eigenvalue $a$ as a parameter~\cite{Uhlmann1992, Braunstein_Caves1994, Safranek2017}.
We define the \textit{in-sector decoherence}  as $\Delta D(a, a + \delta a;t)=1 - \abs{D(a, a + \delta a;t)}$, which characterizes the loss of coherence in the $\cbkt{a, a + \delta a }$ sector. 
Using the connection between the fidelity and QFI of the environment states, we obtain a bound on the in-sector decoherence of the system in terms of the QFI encoded in the environment:

\eqn{\label{eq:decoherence QFI bound}
    \Delta D(a, a + \delta a;t)\geq\frac{\delta a^2}{8}{F}_E(a;t)+\mc O\bkt{\delta a^3}.
}
Thus, for a general factorized system-environment interaction, the QFI acquired by the environment provides a lower bound on the system's in-sector decoherence, this forms the first main result of this work. This lower bound is saturated for pure dephasing dynamics of the system and pure states of the environment, as we now detail.

\textit{Pure dephasing and pure environment states.---}
For pure dephasing dynamics, i.e., $\sbkt{\hat H_S,\hat A_S}=0$, the system-environment propagator takes the form:
\begin{align}
\label{eq:controlled_dephasing}
\hat{\mc U}_{SE}(t,0)
= 
\int \dd a_j \ket{a_j}\bra{a_j}\otimes\hat{\mc U}_E(t;a_j), 
\end{align} 
where $\hat{\mc U}_E(t;a_j)$ represents the unitary evolution of the environment conditioned on the system being in the eigenstate $\ket{a_j}$. In this case, the  coherence transfer corresponds to the total coherence transfer such that $ \rho_{S}\bkt{a_m,a_n;t}= D(a_m,a_n;t)\rho_{S}\bkt{a_m,a_n;0}$, saturating the first inequality in Eq.~\eqref{eq:decohernce fidelity}, with \eqn{
\label{eq:dqfi}D(a_m,a_n;t)=\tr_E\sbkt{\hat\rho_E(0)\hat{\mc U}_E^\dagger(t;a_n)\hat{\mc U}_E(t;a_m)}.} 
Under the additional assumption that $\hat{\rho}_E(0)$ is pure, the second inequality in Eq.~\eqref{eq:decohernce fidelity} is saturated too and we can write the decoherence of density matrix elements that are infinitesimally close to the diagonal as:  \eqn{\label{eq:DeltaDqfi}\Delta D(a, a + \delta a;t)=\frac{\delta a^2}{8}{F}_E(a;t)+\mc O\bkt{\delta a^3}.} Taking the time derivative of both sides allows us to write it in terms of a decoherence rate:
\begin{align}\label{eq:gammapd}
    \Gamma_\mr{PD}(a;t)\equiv \frac{\delta a^2}{8}{\dot F}_E(a;t)+\mc O\bkt{\delta a^3},
\end{align}
which links the pure-dephasing decoherence rate $ \Gamma_\mr{PD}(a;t)$ to the rate at which the environment gains QFI about the system observable. Thus to leading order in the separation, the instantaneous decoherence rate for pure dephasing equals the rate at which the environment gains QFI about the system observable $ a $.

Furthermore, comparing terms at second order in $\delta a$ in Eqs.~\eqref{eq:dqfi} and \eqref{eq:DeltaDqfi} yields~\cite{Pang2014, Liu2015}:
\begin{align}
\label{eq:QFI_F_op}
    F_E(a;t)=&4\left[\avg{\partial_a\hat{\mc U}_E^\dagger(t;a) \partial_a\hat{\mc U}_E(t;a)}_E \right.\non\\
    &\left.- \abs{\avg{\hat{\mc U}_E^\dagger(t;a) \partial_a\hat{\mc U}_E(t;a)}_E}^2\right],
\end{align}
where $\avg{\cdot}_E$ denotes the expectation value over the initial pure state of the environment.

For a semiclassical model wherein the system evolution is described by a classical Hamiltonian $\mathcal{H}_\mr{S}$,  the pure dephasing commutation condition is trivially satisfied.
Replacing then the eigenvalue $a$ with a classical parameter in Eq. \eqref{eq:QFI_F_op} 
is equivalent to the relation between QFI operator and the system scattering matrix reported in Refs. \cite{Bouchet2021, Ke2026, Hupfl2024} and the Fisher information matrix in Ref. \cite{Tsang2016}.

\begin{figure}
    \centering
    \includegraphics[width=\linewidth]{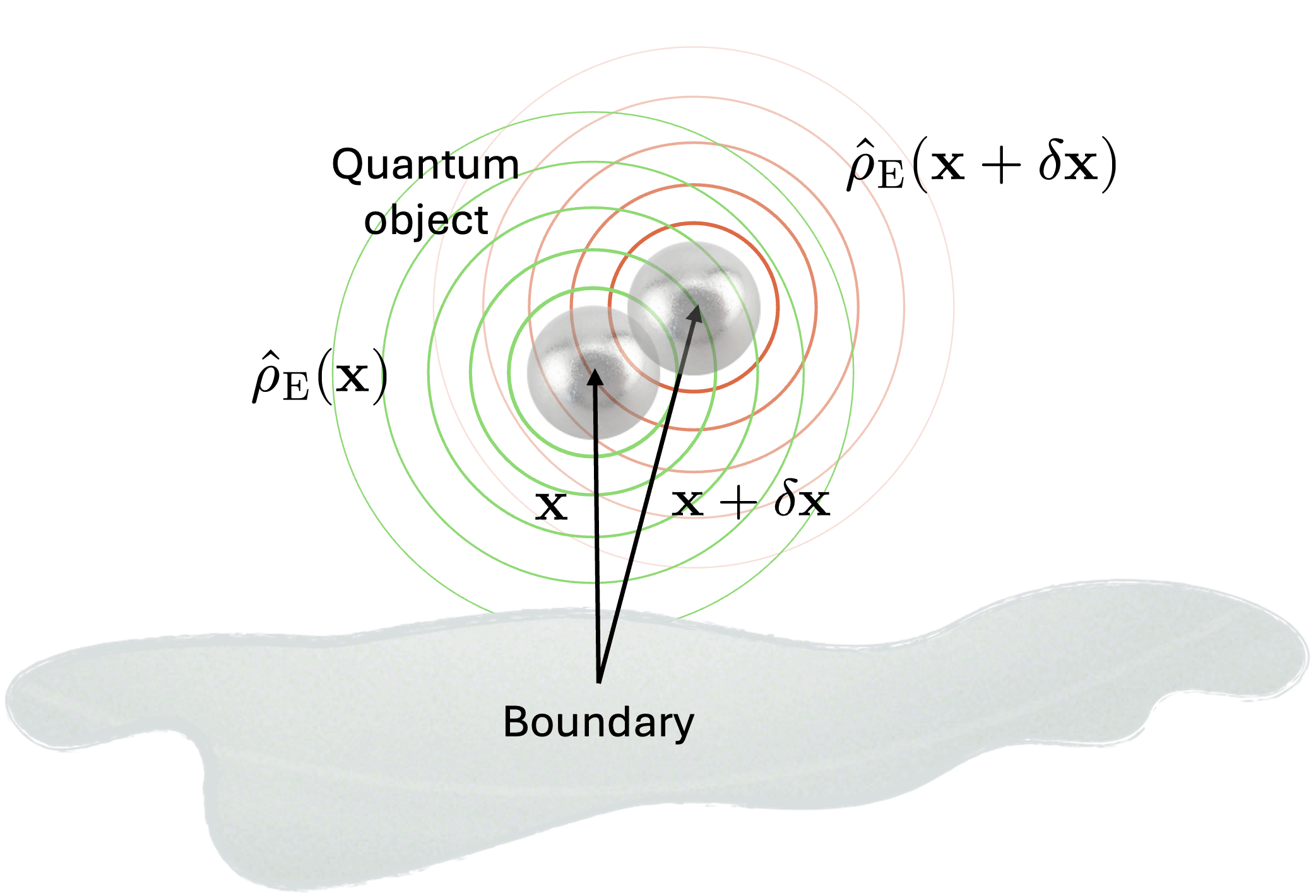}
    \caption{Schematic for the decoherence and Casimir force on a neutral quantum object in a thermal environment. The object is placed at position $\mb x$ or $\mb x +\delta\mb x$ relative to a material boundary that forms part of the environment. Since the environmental Hamiltonian in Eq. \eqref{eq:thermal_E_Ham} depends on the position of the object, so do the corresponding thermal states of the environment $\hat\rho_\mr E(\mb x)$ (green) and $\hat\rho_\mr E(\mb x+\delta \mb x)$ (red). The QFIM of the thermal field can be expressed as the curvature of the Casimir free energy (Eq. \eqref{eq:QFI_Casimir_energy}). }
    \label{fig:fig2}
\end{figure}
\textit{Fluctuation forces and spatial decoherence of a neutral object in terms of QFI.---}We now consider a setup where a neutral object is placed near a macroscopic medium at a position $\mb x$,  interacting with a thermal electromagnetic (EM) environment (see Fig.~\ref{fig:fig2}). Considering that the object can be prepared in a spatial superposition along the $\mb x$ direction, we identify its center-of-mass position $\mb x$ as the parameter of interest being sensed by the environment, which comprises the medium-assisted EM field. Treating the system position observable as a classical parameter $\mb x$, we write the total Hamiltonian pertaining to the  EM environment as 
\begin{align}
\label{eq:thermal_E_Ham}
    \hat {\mc{H}}_E[\mb x] =\hat {H}_E +\hat{H}_\mr{SE}[\mb x].
\end{align}

The thermal state of the EM field  at temperature $T$ takes the form $\hat \rho_E[\mb x] =\mathcal{Z}^{-1}e^{-\hat{\beta \mc {H}}_E[\mb x]}$, where $\mathcal{Z}[\mb x]=\tr \sbkt{e^{-\hat{\beta \mc {H}}_E[\mb x]}}$ is the field partition function and $\beta =1/k_BT$. 
We now define the Casimir free energy  associated with the thermal field environment as
\begin{align}
    \mathcal{E}_\mr C(\mb x)=\mathcal{E}(\mb x)-\mathcal{E}(\mb x\rightarrow \infty),
\end{align}
with $\mathcal{E}(\mb x)=-\beta^{-1}\mr{ln}\mathcal{Z}[\mb x]$ as the Helmholtz free energy of the EM environment  \cite{Kardar_2009}. The Helmholtz free energy at infinity $\mathcal{E}(\mb x\rightarrow \infty)$ is subtracted from $\mathcal{E}(\mb x)$ to renormalize $ \mathcal{E}_\mr C(\mb x)$ and to ensure that $ \mathcal{E}_\mr C(\mb x)$ depends on relative distances to the material boundary only.

The $i$-component of the equilibrium Casimir force on the object, $\mc{F}_{C,i}(\mb x)$, is  defined as the spatial derivative of the Casimir free energy, as~\cite{Kardar2007, Kardar_2009}:
\begin{align}\label{eq:casimir}
    \mc{F}_{C,i}(\mb x)\equiv-\partial_i\mathcal{E}_\mr C(\mb x)=\beta^{-1}\partial_i\mr{ln}\mathcal{Z}(\mb x), 
\end{align}
with $\partial_i = \partial/\partial x_i$ as the gradient along the coordinate $ i$. 

To relate the above fluctuation-induced force with the environment's QFI, we define the Wigner-Smith operator $\hat Q_i(t; \mb x)$  as~\cite{Smith1960}:
\eqn{
\label{eq:Wigner_Smith}
    \hat Q_i(t; \mb x)=&-\ii \hat{\mc U}_{E}^\dagger[t;\mb x]\partial_i\hat{\mc U}_{E}[ t;\mb x],}
where $\hat{\mc U}_{E}[ t; \mb x]=\mr{exp}(-\ii \hat {\mc{H}}_E[\mb x]t/\hbar)$ is the environment propagator. Physically, the above Wigner-Smith operator can be related to the momentum transfer from the field~\cite{Ambichl2017, Bouchet2021}. We show that the equilibrium Casimir force can be expressed in terms of the above Wigner-Smith operator as (see End Matter for proof):
\begin{align}
\label{eq:Fc}
   \mc{F}_{C,i}(\mb x) = -\frac{\ii }{\beta}\avg{\hat Q_i(\ii \hbar \beta; \mb x)}.
\end{align}
This establishes a general relation between  the Casimir force and the momentum imparted by the thermal or vacuum fluctuations of the field, which is the second main result of this work. The above result generalizes the connection between vacuum-induced Casimir force and the Wigner-Smith operator proposed in Ref. \cite{Rachbauer_24} to thermal states.  To connect to QFI we use the quantum Fisher information matrix (QFIM), which generalizes QFI to multiple parameters \cite{Liu_2020}. The correlator of the Wigner-Smith operator is known to provide an upper bound on the QFIM given by $F_{E,ij}(\mb x)\leq4\bkt{\avg{\hat Q_i(\mb x)^\dagger \hat Q_j(\mb x)} - \avg{\hat Q_i(\mb x)}\avg{\hat Q^\dagger_j(\mb x)}}$~\cite{Liu2015, Rachbauer_24}.
Together with Eq.~\eqref{eq:Fc} this relates the Casimir force on a neutral object to the QFI encoded in the thermal field.

Finally, to determine the decoherence of infinitesimally separated off-diagonal terms $\rho_S(\mb x,\mb x+\delta \mb x;t)$ of the system density matrix, we consider the environment QFIM, $F_{E, ij}$, associated with the system coordinates $i$ and $j$. Considering the fidelity between two infinitesimally separated environmental states $\hat \rho_E(\mb x)$ and $\hat \rho_E(\mb x+\delta \mb x)$, we find the QFIM elements bounded by the energy curvature (see End Matter):
\begin{align}
\label{eq:QFI_Casimir_energy}
    F_{E,ij}(\mb x)\leq\beta\sbkt{\avg{\partial_i\partial_j\hat {\mc H}_E\sbkt{\mb x}}-\partial_i\partial_j\mc E_C(\mb x)}.
\end{align}
It is worth highlighting two special cases: (i) for a linear Hamiltonian in $\mb x$, $\partial_i\partial_j\hat {\mc H}\sbkt{\mb x}=0$, the QFIM is bounded by the curvature of the Casimir energy only, i.e., $F_{E,ij}(\mb x)\leq-\beta\partial_i\partial_j\mc E_C(\mb x)$, for example \cite{Kardar2007, Laeuger2026}.  (ii) For a linear Hamiltonian which also satisfies $\sbkt{\hat {\mc H}_E\sbkt{\mb x},\hat {\mc H}_E\sbkt{\mb x+\delta \mb x}}=0 $,
the QFIM is exactly given by the Casimir force gradient \cite{Jakubec2024, Jakubec_2025}:
\begin{align}
\label{eq:case_two}
    F_{E,ij}(\mb x)=-\beta\partial_i\partial_j\mc E_C(\mb x).
\end{align}

Furthermore, we can use the Markov approximation to make a connection between the Casimir force gradient in Eq. \eqref{eq:case_two} and the equilibrium decoherence through the bound in Eq. \eqref{eq:decoherence QFI bound}. Introducing a time interval $\Delta t$ that represents the coarse-graining time of the Markov approximation,
we find the spatial decoherence in one time step $\Delta t$ to be:
\begin{align}
\label{eq:rate_Casimir}
    \Delta D_\mr C(\mb x, \mb x+\delta\mb x;\Delta t)\geq-\frac{\beta}{8}\partial_i\partial_j\mathcal{E}_\mr C(\mb x)\delta x_i\delta x_j,
\end{align}
which implies that decoherence in a thermal environment is bounded by the gradient of the Casimir force. For particular models with neutral point-like particles interacting with thermal EM field near media, decoherence and heating rates consistent with the above result have  been calculated in Refs. \cite{Martinetz2022, Jakubec_2025, Lednev2026, CarlosandUros2026}.

\textit{Conclusions.---}In conclusion, we have established an information-theoretic description of decoherence and fluctuation-induced forces in open quantum systems in terms of the QFI encoded in their environments. Specifically, considering a factorized system-environment interaction, we derive a general bound on the transfer of system coherence in terms of the fidelity between environmental states conditioned on different system eigenstates (Eq.~\eqref{eq:decohernce fidelity}). For continuous system observables, this relation yields a lower bound on decoherence in terms of the environmental QFI (Eq.~\eqref{eq:decoherence QFI bound}). The bound is saturated for pure-dephasing dynamics with an initially pure environment, in which case the decoherence rate corresponds to the rate at which the environment acquires information about the system observable (Eq.~\eqref{eq:gammapd}).

We further establish a connection between fluctuation-induced forces on a neutral object immersed in a thermal EM field, and the QFI encoded in the field about its position. We express the equilibrium Casimir force in terms of the Wigner-Smith operator (Eq.~\eqref{eq:Fc}), and derive a bound on the environmental QFIM in terms of the curvature of the Casimir free energy (Eq. \eqref{eq:QFI_Casimir_energy}). For a Hamiltonian linear in the object's position and commuting at different positions, this bound becomes an equality, relating the environmental QFIM directly to the Casimir force gradient (Eq. \eqref{eq:case_two}). Finally, we use a Markov approximation to relate the equilibrium decoherence to the QFIM and thus to the Casimir force gradient (Eq. \eqref{eq:rate_Casimir}). 

Our results establish a connection between the nonequilibrium dynamics and equilibrium properties of an open quantum system on the one hand, and the information encoded in its environment on the other. These relations may have implications for various phenomena across open quantum systems and quantum metrology. For example, given the previous connection between the scattering matrix of a classical optical medium and the QFI carried by an illuminating field~\cite{Bouchet2021}, we  extend such a relation to incorporate the quantum dynamics of the scattering object, including its decoherence. Our results are of particular relevance to optically levitated nanoparticles, which provide a promising platform for investigating both decoherence and fluctuation-induced forces~\cite{ORI21, Jakubec2024, Rudolph2024, Jakubec_2025}. Recent advances in the control of multiple levitated nanoparticles, including tunable non-Hermitian couplings~\cite{Liska2024,Reisenbauer2024,Egyed2026}, alongside developments in quantum measurement and control of coupled mechanical systems~\cite{Carlton2012,Sillanpaa2016,Moller2017,Sillanpaa2021,Thomas2021,Dassonneville2021,Rodrigues2024}, open a route toward experimental tests of our coherence bound. In particular, one mechanical subsystem could serve as a controllable environment for another, allowing the information acquired by the former to be compared directly with the coherence lost by the latter.

Finally, recent works have established that black holes  can induce decoherence of spatial superpositions~\cite{DSW20222, DSW_Killing, Chen2024, Wei2024}.  Our results can be extended to examine decoherence of systems interacting with quantum fields in the presence of gravity as well as for systems undergoing noninertial motion in flat spacetime~\cite{Jakubec2026, PWM_KS2024},  thus characterizing the influence of spacetime geometry on the information acquired by an environment.  This could provide an information-theoretic perspective on the fundamental limits to quantum coherence in gravitational environments and causal horizons~\cite{Danielson2026}.

\textit{Acknowledgments.---}We acknowledge helpful discussions with Chris Jarzynski, Gabriel Landi, Pierre Meystre, and Piotr T. Grochowski. C.J. would like to thank Uro{\v{s}} Deli{\'{c}} for his support. This research was funded in whole or in part by the Austrian Science Fund (FWF) project 10.55776/PAT8785024. K.S. acknowledges support by the 
National Science Foundation under Grant No. PHY-2418249, the John Templeton Foundation under Award No. 63626, and
the U.S. Department of Energy, Office of Science under Grant No. DESC0026059.

\textit{Note.---}During the work on this manuscript, we became aware of related work by 
Jakob H\"upfl, Stefan Rotter and Benjamin A. Stickler. 

\textit{AI use statement.---}Generative AI tools were used to assist with the proof of Eq.~\eqref{eq:trace_norm_fidelity}, the identification of Duhamel's formula in deriving Eq.~\eqref{eq:Fc}, generating the matrix schematic in Fig.~\ref{fig:fig1}, and language editing and  proofreading of the manuscript. The authors have independently verified all scientific content and take full responsibility for the results and conclusions presented.

\bibliography{QBM}

\newpage
\begin{widetext}
    
\section*{End Matter}
\subsection{Relation between Casimir force and the Wigner-Smith operator}
Let us consider the Wigner-Smith operator as given by Eq.~\eqref{eq:Wigner_Smith}

\begin{align}
\label{eq:Q1}
\hat Q_i(t; \mb x) = -\ii e^{\ii \hat {\mc{H}}_E[\mb{x}] t/\hbar } \partial_i e^{- \ii \hat {\mc{H}}_E[\mb{x}] t/\hbar }=  -\frac{1}{\hbar}  \int_0 ^t \dd \tau ~e^{\ii  \hat {\mc{H}}_E[\mb{x}] (t-\tau)/\hbar } \bkt{\partial_i \hat {\mc{H}}_E [x]}e^{-\ii \hat {\mc{H}}_E[\mb{x}] (t-\tau) /\hbar },
\end{align}
where we have used Duhamel's formula~\cite{Hall2003}:
\begin{align}\label{eq:identity}
\partial_i \sbkt{e^{- y \hat {\mc{H}}_E [\mb{x}]}} = -y \int_0 ^1 \dd s ~ e^{- s y  \hat {\mc{H}}_E [\mb{x}]}\bkt{\partial_i \hat {\mc{H}}_E [\mb{x}]}e^{- (1- s) y  \hat {\mc{H}}_E [\mb{x}]}
\end{align}

Defining  $ \tau'\equiv t - \tau $ in Eq.~\eqref{eq:Q1}:
\eqn{
\hat Q_i(t; \mb x) =&  -\frac{1}{\hbar}  \int_0 ^t \dd \tau ~e^{\ii  \hat {\mc{H}}_E[\mb{x}] \tau/\hbar } \bkt{\partial_i \hat {\mc{H}}_E [x]}e^{-\ii \hat {\mc{H}}_E[\mb{x}] \tau /\hbar }\\
= & \frac{1}{\hbar }\int_0 ^t \dd \tau ~e^{\ii  \hat {\mc{H}}_E[\mb{x}] \tau/\hbar } {\hat {\mc{F}}_i }e^{-\ii \hat {\mc{H}}_E[\mb{x}] \tau /\hbar },
\label{eq:Q2}
}
where we have identified $ \hat {\mc{F}}_i \equiv  -\partial_i \hat {\mc{H}}_E [\mb x]$ as the force operator along the $ i$-direction.
Taking the expectation value of the above over the thermal equilibrium state of the environment, we get:
\eqn{\tr\sbkt{\hat \rho_E \hat {\mc{F}}_i } =  \frac{\hbar }{t} \tr\sbkt{\hat \rho_E 
\hat Q_i(t; \mb x)} ,
\label{eq:avgQ}
}
where we have used the cyclic property of the trace.

It can be further shown that the equilibrium expectation value of the  force operator $ \hat {\mc{F}}_i $ over a thermal state of the environment corresponds to  the $ i$-component of the equilibrium Casimir force. To this end, we use Eqs.~\eqref{eq:casimir} and \eqref{eq:identity} to obtain
\eqn{
\mc{F}_{C, i} =&  \beta^{-1}\partial_i \ln Z = \frac{1}{\beta Z}\tr \sbkt{\partial_i  e^{- \beta \hat {\mc{H}}_E[\mb{x}]}}\\
= & - \frac{1 }{Z}\tr \sbkt{\int_0 ^1\dd s~ e^{- s\beta \hat {\mc{H}}_E[\mb{x}]}\partial_i \hat {\mc{H}}_E[\mb{x}] e^{- (1-s)\beta \hat {\mc{H}}_E[\mb{x}]}}\\
=&  - \frac{1}{Z}\tr\sbkt{e^{- \beta \hat {\mc{H}}_E[\mb{x}]}\partial_i \hat {\mc{H}}_E[\mb{x}] } = \tr\sbkt{\hat \rho_E \hat {\mc{F}}_i }.
}

Making a Wick rotation, from $ t \rightarrow \ii \hbar \beta$ in Eq.~\eqref{eq:avgQ}, we obtain Eq.~\eqref{eq:Fc}.

\subsection{QFIM of thermal states}

To find the QFIM of thermal states associated with the Hamiltonian in Eq. \eqref{eq:thermal_E_Ham}, we start from the expression for the QFIM for a general mixed state $\hat{\rho}(\mb x)=\sum_\mu p_\mu\ket{\mu}\bra{\mu}$ \cite{Liu_2020}:
\begin{align}
    F_{E,ij}(\mb x)=2\sum_{\mu\nu}\frac{\partial_i\rho_{\mu\nu}\partial_j\rho^\dagger_{\mu\nu}}{p_\mu+p_\nu}.
\end{align}
where $\ket{\mu}$ are the energy eigenstates of $\hat{\mathcal{H}}\sbkt{\mb x}$ and we use the shorthand notation $\partial_i\rho_{\mu\nu}=\bra{\mu}\partial_i\hat\rho\ket{\nu}$.

To find $\partial_i\hat{\rho}$ we once again use Duhamel's formula in Eq. \eqref{eq:identity} and get~\cite{Hall2003}:
\begin{align}
    \partial_i\hat{\rho}=\beta\int_0^1\dd s\hat{\rho}^s\delta\hat {\mc{F}}_i\hat\rho^{1-s},
\end{align}
where $\delta \hat {\mc{F}}_i=\hat {\mc{F}}_i-\avg{\hat {\mc{F}}_i}$. Substituting the state into this expression immediately yields:
\begin{align}
    \partial_i\rho_{\mu\nu}=\beta\int_0^1\dd s p^s_\mu p_\nu^{1-s}\bkt{\delta\hat {\mc{F}}_i}_{\mu\nu}.
\end{align}
Defining $\ell_{\mu\nu}= \int _0^1 \dd sp^s_\mu p_\nu^{1-s}$, we can write the QFIM as:
\begin{align}
    F_{E,ij}(\mb x)=2\beta^2\sum_{\mu\nu}\frac{\ell_{\mu\nu}^2\bkt{\delta \hat {\mc{F}}_i}_{\mu\nu}\bkt{\delta \hat {\mc{F}}_j^\dagger}_{\mu\nu}}{p_\mu+p_\nu}.
\end{align}
Next we use the fact that $2\ell_{\mu\nu}^2/\bkt{p_\mu+p_\nu}\leq \ell_{\mu\nu}$ to write the bound:
\begin{align}
    F_{E,ij}(\mb x)\leq\beta ^2 \sum_{\mu\nu}\ell_{\mu\nu}\bkt{\delta \hat {\mc{F}}_i}_{\mu\nu}\bkt{\delta \hat {\mc{F}}_j^\dagger}_{\mu\nu}
\end{align}
The expression that bounds the QFIM can be written as $\mc C_{ij}(\mb x)=\int_0^1\dd s\tr \sbkt{\hat \rho^s\delta \hat {\mc{F}}_i\hat \rho ^{1-s}\delta \hat {\mc{F}}_j}$, which is simply the Kubo-Mori correlation function of force fluctuations~\cite{Liu_2020}.  Using the Casimir force as defined in Eq. \eqref{eq:casimir}, $\mc C_{ij}(\mb x)$ can be written as:
\begin{align}
    \mc C_{ij}(\mb x)=\beta^{-1}\sbkt{\avg{\partial_i\partial_j\hat {\mc H}\sbkt{\mb x}}-\partial_i\partial_j\mc E_C(\mb x)}.
\end{align}
This expression can be interpreted as curvature of the potential seen by the object or equivalently the force gradient. The first term represents the contribution arising directly from a non-zero curvature of the Hamiltonian, whereas the second term is the curvature of the Casimir energy. Using this expression, we can write the bound on the QFIM as given by Eq.~\eqref{eq:QFI_Casimir_energy} in the main text.
\end{widetext}

\end{document}